\documentclass[11pt,a4paper]{article}

\usepackage[T1]{fontenc}
\usepackage[utf8]{inputenc}
\usepackage{lmodern}
\usepackage[margin=1in]{geometry}
\usepackage{amsmath,amssymb,amsthm}
\usepackage{bm,mathrsfs}
\usepackage{graphicx}
\usepackage{booktabs,array}
\usepackage{enumerate}
\usepackage[round,authoryear]{natbib}
\usepackage{authblk}
\usepackage{microtype}
\usepackage{xcolor}
\usepackage[hidelinks]{hyperref}
\hypersetup{
  pdftitle={Robust Online Estimation and Inference for High-Dimensional Expected Shortfall Regression with Streaming Data},
  pdfauthor={Yue Wang, Ling Peng, Yan Yu, Heng Lian}
}

\graphicspath{{Fig/}}
\allowdisplaybreaks[1]
\IfFileExists{dsfont.sty}{\usepackage{dsfont}\newcommand{\ind}{\mathds{1}}}{\newcommand{\ind}{\boldsymbol{1}}}

\theoremstyle{plain}
\newtheorem{assumption}{Assumption}

\newtheorem{thm}{Theorem}
\theoremstyle{remark}
\newtheorem{rmk}{Remark}
\DeclareMathOperator*{\argmin}{arg min}
\DeclareMathOperator{\sign}{sign}
\DeclareMathOperator{\supp}{supp}
\newcommand{\vzero}{\bm{0}}
\newcommand{\va}{\bm{a}}
\newcommand{\ve}{\bm{e}}
\newcommand{\vg}{\bm{g}}
\newcommand{\vr}{\bm{r}}
\newcommand{\vs}{\bm{s}}
\newcommand{\vu}{\bm{u}}
\newcommand{\vv}{\bm{v}}
\newcommand{\vx}{\bm{x}}
\newcommand{\vD}{\bm{D}}
\newcommand{\vH}{\bm{H}}
\newcommand{\vJ}{\bm{J}}
\newcommand{\vV}{\bm{V}}
\newcommand{\valpha}{\bm{\alpha}}
\newcommand{\vbeta}{\bm{\beta}}
\newcommand{\vtheta}{\bm{\theta}}
\newcommand{\vSigma}{\bm{\Sigma}}
\newcommand{\trans}{^{\top}}
\newcommand{\mbR}{\mathbb{R}}
\newcommand{\mbE}{\mathbb{E}}
\newcommand{\mbI}{\mathbb{I}}
\newcommand{\mbP}{\mathbb{P}}
\newcommand{\calD}{\mathcal{D}}
\newcommand{\calI}{\mathcal{I}}
\newcommand{\calL}{\mathcal{L}}
\newcommand{\calN}{\mathcal{N}}
\newcommand{\wt}[1]{\widetilde{#1}}
\newcommand{\wh}[1]{\widehat{#1}}
\newcommand{\ol}[1]{\overline{#1}}
\newcommand{\ul}[1]{\underline{#1}}
\newcommand{\eq}[1]{\begin{equation*}#1\end{equation*}}
\newcommand{\eqn}[1]{\begin{equation}#1\end{equation}}
\newcommand{\al}[1]{\begin{align*}#1\end{align*}}
\newcommand{\up}[1]{^{(#1)}}

\title{Robust Online Estimation and Inference for High-Dimensional Expected Shortfall Regression with Streaming Data}
\author[1]{Yue Wang}
\author[2]{Ling Peng\thanks{Correspondence to Ling Peng, School of Statistics and Data Science, Jiangxi University of Finance and Economics, Nanchang, Jiangxi, China. Email: \href{mailto:pengling@jxufe.edu.cn}{pengling@jxufe.edu.cn}.}}
\author[3]{Yan Yu}
\author[4,5]{Heng Lian}
\affil[1]{School of Management, University of Science and Technology of China, Hefei, China}
\affil[2]{School of Statistics and Data Science, Jiangxi University of Finance and Economics, Nanchang, Jiangxi, China}
\affil[3]{Department of Operations, Business Analytics, and Information Systems, University of Cincinnati, Cincinnati, OH, USA}
\affil[4]{CityUHK Shenzhen Research Institute, Shenzhen, China}
\affil[5]{Department of Mathematics, City University of Hong Kong, Hong Kong, China}

\date{}

\begin{document}
\maketitle

\begin{abstract}
We study high-dimensional expected shortfall regression for data arriving in batches without retaining past individual observations. Our two-step procedure combines convolution-smoothed quantile Lasso with adaptive
Huber regression on generated responses. We replace historical losses by renewable quadratic summaries that retain both scores and generalized curvature, since the loss gradient need not vanish at an $\ell_1$-penalized estimate. We derive non-asymptotic oracle inequalities accounting for sampling variability, smoothing and Huber biases,
first-stage estimation error, and accumulated Taylor remainders.
A renewable one-step estimator uses the transported Huber score and
a Dantzig estimate of an inverse-curvature direction. We establish its
asymptotic normality and construct pointwise confidence intervals.
Simulations and an application to flood-insurance claims show that the
procedure closely tracks cumulative offline analysis, with storage
determined by the covariate dimension rather than the number of
observations.
\end{abstract}

\medskip

\section{Introduction}
\label{sec-intro}

Many modern data streams are generated in settings where decisions must be
updated as new observations arrive, but earlier individual-level records cannot
be stored or revisited. Examples include transaction monitoring, insurance
claims, environmental surveillance, and continuously updated health records.
In such applications, changes in the centre of a response distribution are often
less consequential than changes in its tail. This makes it important to
characterize tail behaviour.

For an integrable real-valued random variable $Y$ with distribution function
$F_Y$, the lower-tail quantile and expected shortfall at level
$\tau\in(0,1)$ are
\eq{
Q_\tau(Y)=\inf\{y:F_Y(y)\geq\tau\},
\qquad
S_\tau(Y)=\frac{1}{\tau}\int_0^\tau Q_u(Y)du.
}
When $F_Y$ is continuous at $Q_\tau(Y)$,
$S_\tau(Y)=\mbE[Y\mid Y\leq Q_\tau(Y)]$.
Thus, the quantile describes the boundary of the lower tail, whereas
expected shortfall (ES), also known as the lower-tail superquantile,
measures the average outcome beyond that boundary.
The corresponding upper-tail version follows by changing signs.
Regression models for conditional ES are useful because they allow
the effects of a large collection of covariates on tail severity to
differ from their effects on the conditional mean or on the quantile
threshold. ES has a long history in risk measurement and stochastic
optimization
\citep{rockafellaruryasev2000optimization,rockafellaruryasev2002conditional,
acerbitasche2002coherence}.
Conditional ES regression complements classical quantile regression
\citep{koenkerbassett1978regression} by allowing covariates to affect
tail severity differently from the conditional mean or the quantile threshold.

A basic difficulty is that ES is not elicitable by itself: there is no strictly
consistent loss whose unique target is ES alone. It is, however, jointly
elicitable with its associated quantile \citep{fissler2016higher}, a fact that
underlies joint and dynamic quantile--ES regression
\citep{dimitriadisbayer2019joint,pattonziegelchen2019dynamic}.
This leads naturally to two-step regression. One first estimates the conditional
quantile and then forms a surrogate response whose conditional mean identifies
the conditional ES. The untruncated pseudo-response moment has an
orthogonality property: its first derivative with respect to the quantile
coefficient vanishes at the true coefficient. Huberization introduces an
additional truncation-dependent term. Both effects must be controlled when
the high-dimensional quantile coefficient is re-estimated after every batch.

For data available in offline settings, substantial progress has been
made on this problem. \citet{he2023robust} developed a computationally
efficient robust two-step procedure for ES regression with many regressors.
\citet{zhang2025high} introduced sparse high-dimensional ES estimation and
debiased inference, \citet{wu2025linear} studied robust estimation and
linear-hypothesis testing under heavy-tailed errors, and
\citet{yu2025nonparametric} developed nonparametric estimation and inference
in a reproducing kernel Hilbert space.
These developments build on robust mean regression
\citep{catoni2012challenging,sun2020adaptive,wang2025regularized}
and on debiasing methods for high-dimensional models
\citep{vandgeer2014asymptotically,javanmardmontanari2014confidence}.
The first stage is also closely connected to convolution smoothed
high-dimensional quantile regression, which replaces the nondifferentiable
check loss by a smooth convex surrogate and permits gradient-based
computation and local curvature analysis
\citep{fernandes2021smoothing,tan2022high,he2023smoothed,man2024unified}.
These methods, however, are designed for an offline sample and require
repeated access to all observations. Re-fitting them on the entire history
whenever a new batch arrives defeats the storage and access constraints
that motivate streaming analysis.

Online-updating methods replace historical raw data by recursively updated
estimating-equation or curvature summaries
\citep{schifano2016online,luosong2020renewable}.
For tail regression, \citet{xie2025statistical} developed online estimation
and debiased inference for convolution smoothed quantile regression.
Concurrent work by \citet{rao2026renewable} considers renewable estimation
and coordinatewise inference for high-dimensional ES regression with a
quadratic second-stage loss. Our setting requires a different robustification
and inferential analysis. A key point under $\ell_1$ regularization is that
a penalized estimator does not generally set the unpenalized score to zero.
Omitting the linear term from a historical Taylor expansion therefore leaves
a first-order approximation error, even when the Hessian is retained.
We instead preserve the historical gradients at both stages, apply adaptive
Huber losses to the pseudo-responses, and assume only finite conditional
moments of order $q>2$. We also allow a general prespecified linear functional,
estimate its inverse-curvature direction without support sparsity but
under a bounded $\ell_1$ norm, and use
a separately truncated and globally centred score-covariance estimator.
Huberization makes both curvature and clipping bias batch-dependent,
while sequential quantile estimation changes the pseudo-responses and
the locations of the Huber knots.

The combination of high dimensionality, two-step identification, streaming
updates, and heavy tails creates several technical obstacles. First,
convolution smoothing is needed to transport quantile curvature, but it
introduces a smoothing bias and a localized kernel Hessian whose stochastic
fluctuation must be controlled uniformly over sparse neighbourhoods.
Second, the quantile error enters the ES step through a nonsmooth indicator.
For the untruncated moment, population orthogonality makes its leading
contribution second order; Huberization adds a truncation-dependent term,
and the empirical increment still requires simultaneous prediction control
and $\ell_1$-error control. Third, the Huber curvature changes; hence an
ordinary smooth Taylor argument misses boundary-crossing terms.
Finally, valid inference requires expansion of every transported score,
including the current batch, and a variance estimator that remains stable
when the ES pseudo-response is heavy-tailed and the clipped score is not
exactly centred.

We resolve these issues with a two-step gradient-preserving renewable procedure.
At each stage, the current batch contributes its exact loss. Each previous
batch contributes a local quadratic expansion at the estimate available when
that batch was processed, with both its gradient and generalized curvature
retained. The first stage applies this construction to a convolution smoothed
quantile Lasso. The second stage applies it to an adaptive-Huber Lasso based on
the surrogate ES responses. The resulting summaries have dimension depending
on $p$, but their storage does not grow with the number of observations or
batches. For inference, we combine the transported Huber score with a
design-based Dantzig estimate of the inverse-curvature direction.
A separate recursion stores truncated first and second score moments,
yielding a robust sandwich variance estimator without retaining
historical responses.

The main contributions are as follows.
\begin{enumerate}[(c)]
\item We propose a robust renewable estimator for both components of a sparse
joint quantile--ES model. The full-Taylor summaries preserve historical
first-order information in both penalized stages and reduce the transport
error to a second-order remainder. This is essential here because the
unpenalized score need not vanish at the Lasso solution in either stage.

\item We establish high-probability prediction bounds and $\ell_1$-error bounds
simultaneously over all processed batches. The bounds separate ordinary
sampling fluctuation from quantile smoothing bias, Huber clipping bias,
first-stage propagation, and historical Taylor transport. They therefore
give explicit conditions under which the renewable estimators attain the
usual cumulative-sample Lasso orders. Because the historical gradients are
retained, the bounds do not contain an exponentially accumulating batch factor.

\item For inference, we construct a renewable one-step correction for a
prespecified low-dimensional target, such as an individual ES coefficient
or a fixed weighted combination of several coefficients. The required
projection direction is estimated solely from accumulated design summaries.
It may be dense, subject to a bounded $\ell_1$ norm, and its estimation
does not require support recovery. We establish a finite-sample linear
representation that separates the effects of projection estimation,
curvature approximation, Huber robustification, first-stage surrogate
responses, and historical score transport. Under explicit growth and
tuning conditions, these remainder terms become asymptotically negligible,
leading to pointwise asymptotically normal inference at a prespecified batch.

\item We develop a fully renewable robust variance estimator with a
truncation level that may differ from the Huber level used for estimation.
We prove its consistency and the asymptotic validity of studentized Wald
intervals under finite conditional $q$th moments for some $q>2$.
The proof also supplies a local sparse kernel empirical-process bound
for the same-batch quantile Hessian and controls Huber-knot crossings
directly; population compatibility is derived from the stated covariance
condition rather than imposed separately.
\end{enumerate}

The remainder of the paper is organized as follows.
Section~\ref{sec:model} introduces the joint quantile--ES model and
presents the renewable penalized estimators.
Section~\ref{sec-online-inference} develops the one-step estimator and robust
variance recursion. Section~\ref{sec:theory} gives the nonasymptotic estimation
bounds, Bahadur representation, asymptotic normality, and variance consistency.
Sections~\ref{sec:simulation}-\ref{sec:real} report the simulation studies
and a real-data application, and Section~\ref{sec:conclusion} concludes
the paper. The online supplement contains the auxiliary lemmas, proofs of
the main results, and additional computational and implementation details.

\section{Model and renewable penalized estimation}
\label{sec:model}

Consider a streaming setting in which observations arrive sequentially in
batches. Let
$\calD_b^*=\{\calD\up{1},\calD\up{2},\ldots,\calD\up{b}\}$
denote the collection of the first $b$ batches, where
$\calD\up{j}=\{(y_i\up{j},\vx_i\up{j}):i=1,\cdots,n_j\}$
for $j=1,\cdots,b$.
Here, $y_i\up{j}\in\mbR$ is a scalar response,
$\vx_i\up{j}\in\mbR^p$ is a $p$-dimensional covariate vector,
and $n_j=|\calD\up{j}|$ is the size of the $j$-th batch.
The cumulative sample size after processing the first $b$ batches is
$N_b=\sum_{j=1}^b n_j$.

For a prespecified quantile level $\tau\in(0,1)$, we consider the joint
linear conditional quantile and expected shortfall models
\eqn{
\label{eq:model}
Q_\tau(y\mid\vx)=\vx\trans\valpha^*(\tau),
\qquad
S_\tau(y\mid\vx)=\vx\trans\vbeta^*(\tau),
}
where $\valpha^*(\tau),\vbeta^*(\tau)\in\mbR^p$ denote the unknown
quantile and expected shortfall regression parameters, respectively.
For notational simplicity, we suppress the dependence on $\tau$ whenever
no confusion arises. We allow the dimension $p$ to be larger than both
the individual batch size $n_b$ and the cumulative sample size $N_b$.
The sparse structure is characterized by
$s_q=\|\valpha^*\|_0\ll p$ and $s_e=\|\vbeta^*\|_0\ll p$.

\subsection{Online smoothed quantile Lasso estimator}
\label{subsec-online-quantile}

We first estimate the conditional quantile coefficient
$\valpha^*$ from streaming data. Let
$\rho_\tau(u)=u(\tau-\mbI\{u<0\})$
be the check loss. Let $K$ be a continuous kernel supported
on $[-A_K,A_K]$, where $A_K>0$ is fixed, satisfying
$K(v)\ge0$, $K(v)=K(-v)$, and $\int_{\mbR}K(v)dv=1$.
Additional regularity conditions on $K$ are stated in
Assumption~\ref{ass:quantile}. For $h>0$, define
\eq{
K_h(v):=h^{-1}K(v/h),
\qquad
\mathbb K(u):=\int_{-\infty}^u K(v)dv.
}
To smooth the check loss at the origin, we use its convolution
smoothed version
\citep{fernandes2021smoothing,tan2022high,shi2025decentralized}
\eq{
\ell_{\tau,h}(u)
=
\int_{\mbR}\rho_\tau(u-v)K_h(v)dv.
}

For batch $\calD\up{j}$, define
$\calL_q\up{j}(\valpha)
:=\sum_{i=1}^{n_j}
\ell_{\tau,h_j}(y_i\up{j}-(\vx_i\up{j})\trans\valpha)$,
where $h_j>0$ is the bandwidth.
The loss $\calL_q\up{j}$ is convex and twice continuously
differentiable. Its derivatives and the offline counterpart
are given in online Appendix~C.1.
We initialize the procedure using the first batch:
\eq{
\breve\valpha\up{1}
\in\argmin_{\valpha\in\mbR^p}
\left\{
\frac1{n_1}\calL_q\up{1}(\valpha)
+\lambda_q\up{1}\|\valpha\|_1
\right\}.
}
For $b\ge2$, the current batch contributes its exact loss,
while each historical loss is replaced by its quadratic
expansion at $\breve\valpha\up{j}$, retaining both the gradient
and curvature terms.
For recursive implementation, define
$\wt\vH_q\up{b-1}
:=\sum_{j=1}^{b-1}
\nabla^2\calL_q\up{j}(\breve\valpha\up{j})$
and
$\wt\vr_q\up{b-1}
:=\sum_{j=1}^{b-1}
\{\nabla^2\calL_q\up{j}(\breve\valpha\up{j})
\breve\valpha\up{j}
-\nabla\calL_q\up{j}(\breve\valpha\up{j})\}$.
Ignoring the Taylor remainders and terms independent of $\valpha$,
the online surrogate loss can then be written as
\eqn{
\label{eq:q_surrogate}
\breve{\calL}_q\up{b}(\valpha)
=
\frac1{N_b}
\left\{
\calL_q\up{b}(\valpha)
+\frac12\valpha\trans\wt\vH_q\up{b-1}\valpha
-\valpha\trans\wt\vr_q\up{b-1}
\right\}.
}
The proposed online smoothed quantile Lasso estimator is
\eqn{
\label{eq:q-update}
\breve\valpha\up{b}
:=
\argmin_{\valpha\in\mbR^p}
\left\{
\breve{\calL}_q\up{b}(\valpha)
+\lambda_q\up{b}\|\valpha\|_1
\right\}.
}

After computing $\breve\valpha\up{b}$, we update the summaries as
\eq{
\wt\vH_q\up{b}
=
\wt\vH_q\up{b-1}
+\nabla^2\calL_q\up{b}(\breve\valpha\up{b})
}
and
\eq{
\wt\vr_q\up{b}
=
\wt\vr_q\up{b-1}
+\nabla^2\calL_q\up{b}(\breve\valpha\up{b})
\breve\valpha\up{b}
-\nabla\calL_q\up{b}(\breve\valpha\up{b}).
}
Initialize $\wt\vH_q\up{0}=\mathbf0$ and
$\wt\vr_q\up{0}=\mathbf0$.
For the quantile step, it suffices to retain
$\{\breve\valpha\up{b},\wt\vH_q\up{b},\wt\vr_q\up{b}\}$
after processing batch $b$.
The estimator is computed by proximal gradient descent,
using $\breve\valpha\up{b-1}$ as a warm start.
The updates are given in online Appendix~C.1.

\subsection{Online robust expected shortfall Lasso estimator}
\label{subsec-online-es}

The second step estimates the high-dimensional expected shortfall
coefficient $\vbeta^*$. For the $i$-th observation in the $j$-th
batch, define the pseudo-response
\eqn{
\label{eq:estimated-pseudo-response}
Z_i\up{j}(\valpha)
=
\left(y_i\up{j}-(\vx_i\up{j})\trans\valpha\right)
\mbI\left\{
y_i\up{j}\le(\vx_i\up{j})\trans\valpha
\right\}
+\tau(\vx_i\up{j})\trans\valpha.
}
Let $F_{y\mid\vx}(\cdot\mid\vx)$ denote the conditional distribution
function of $y$ given $\vx$. If it is continuous at
$\vx\trans\valpha^*$, then
\eq{
\mbE[Z_i\up{j}(\valpha^*)\mid\vx_i\up{j}]
=
\tau S_\tau(y_i\up{j}\mid\vx_i\up{j})
=
\tau(\vx_i\up{j})\trans\vbeta^*.
}
Thus, $\vbeta^*$ can be identified by regressing
$Z_i\up{j}(\valpha^*)$ on $\tau\vx_i\up{j}$.

To accommodate heavy-tailed pseudo-response errors, following
\cite{wu2025linear}, we use the adaptive Huber loss
\citep{sun2020adaptive}
\eq{
\ell_\kappa(u)
:=
\frac{u^2}{2}\mbI(|u|\leq\kappa)
+
\left(\kappa|u|-\frac{\kappa^2}{2}\right)
\mbI(|u|>\kappa),
}
with score function
\eqn{
\label{eq:huber-score}
\psi_\kappa(u)
:=
\ell_\kappa'(u)
=
\sign(u)\min(|u|,\kappa).
}
After computing $\breve\valpha\up{j}$, define
$\breve Z_i\up{j}:=Z_i\up{j}(\breve\valpha\up{j})$
for $i=1,\ldots,n_j$.
For $\kappa_j>0$, define the batchwise robust expected shortfall loss
$\calL_e\up{j}(\vbeta;\breve\valpha\up{j})
:=\sum_{i=1}^{n_j}
\ell_{\kappa_j}
(\breve Z_i\up{j}-\tau(\vx_i\up{j})\trans\vbeta)$.
For comparison with the renewable approximation, consider the
full-history estimator with the batchwise pseudo-responses held fixed:
\eqn{
\label{eq:offline-es-estimator}
\wh\vbeta_{\rm off}\up{b}
:=
\argmin_{\vbeta\in\mbR^p}
\left\{
\ol{\calL}_e\up{b}(\vbeta)
+\tau\lambda_e\up{b}\|\vbeta\|_1
\right\},
}
where
$\ol{\calL}_e\up{b}(\vbeta)
:=N_b^{-1}\sum_{j=1}^{b}
\calL_e\up{j}(\vbeta;\breve\valpha\up{j})$.
This comparator retains $\breve\valpha\up{j}$ in each batch.
It differs from the cumulative offline benchmark in
Sections~\ref{sec:simulation} and \ref{sec:real}, which refits both stages.

Following the renewable construction in the first step, define the
historical summaries
$\wt\vH_e\up{b-1}
:=\sum_{j=1}^{b-1}
\nabla^2\calL_e\up{j}
(\breve\vbeta\up{j};\breve\valpha\up{j})$
and
\eq{
\wt\vr_e\up{b-1}
:=
\sum_{j=1}^{b-1}
\left[
\nabla^2\calL_e\up{j}
(\breve\vbeta\up{j};\breve\valpha\up{j})
\breve\vbeta\up{j}
-
\nabla\calL_e\up{j}
(\breve\vbeta\up{j};\breve\valpha\up{j})
\right].
}
The corresponding online surrogate loss is
\eq{
\breve{\calL}_e\up{b}(\vbeta)
=
\frac1{N_b}
\left\{
\calL_e\up{b}(\vbeta;\breve\valpha\up{b})
+\frac12\vbeta\trans\wt\vH_e\up{b-1}\vbeta
-\vbeta\trans\wt\vr_e\up{b-1}
\right\}.
}
The online robust expected shortfall Lasso estimator is
\eqn{
\label{eq:online-es-estimator}
\breve\vbeta\up{b}
:=
\argmin_{\vbeta\in\mbR^p}
\left\{
\breve{\calL}_e\up{b}(\vbeta)
+\tau\lambda_e\up{b}\|\vbeta\|_1
\right\}.
}
The summaries are initialized at
$\wt\vH_e\up{0}=\mathbf0$ and $\wt\vr_e\up{0}=\mathbf0$.
After each update, the current-batch score and curvature
contributions are added to the historical summaries.
The recursions are given in online Appendix~C.2.
For later computation and theoretical analysis, let
$r_{e,i}\up{j}(\vbeta)
=\breve Z_i\up{j}-\tau(\vx_i\up{j})\trans\vbeta$.
Then
\eqn{
\label{eq:E_gradient}
\nabla\calL_e\up{j}(\vbeta;\breve\valpha\up{j})
=
-\tau\sum_{i=1}^{n_j}
\vx_i\up{j}\psi_{\kappa_j}
(r_{e,i}\up{j}(\vbeta)),
}
and, at points where the Huber loss is twice differentiable,
\eqn{
\label{eq:E_curvature}
\nabla^2\calL_e\up{j}(\vbeta;\breve\valpha\up{j})
=
\tau^2\sum_{i=1}^{n_j}
\vx_i\up{j}(\vx_i\up{j})\trans
\mbI\left\{
|r_{e,i}\up{j}(\vbeta)|\le\kappa_j
\right\}.
}
At residuals equal to $\pm\kappa_j$, we use the displayed indicator
formula as the convention for the stored curvature.
The Huber-score increment uses its almost-everywhere derivative;
the associated boundary-crossing remainder is controlled in
Lemma~A.8. The optimization problem in
\eqref{eq:online-es-estimator} is solved using the same proximal
gradient scheme as in the first step, with
$\breve\vbeta\up{b-1}$ as a warm start.

\section{Online debiased inference}
\label{sec-online-inference}

\subsection{Debiased inference for linear functionals}
\label{subsec-online-debiasing}

We next develop a renewable inference procedure for a low-dimensional
linear functional of the high-dimensional expected shortfall coefficient.
Let
\eq{
\vartheta_a^*:=\va\trans\vbeta^*,
\qquad
\va\in\mbR^p,
\qquad
\|\va\|_2=1,
}
where $\va$ is a prespecified loading vector.
In particular, coordinatewise inference for the $k$-th component of
$\vbeta^*$ corresponds to $\va=\ve_k$.

The $\ell_1$ penalty in \eqref{eq:online-es-estimator} introduces
regularization bias, so $\breve\vbeta\up{b}$ is not directly suitable
for inference. We therefore construct a one-step correction based
on the renewable expected shortfall score.
After batch $b$ has been processed, define the renewable transported
score by
\eqn{
\label{eq:transported-es-score}
\breve\vg_e\up{b}
:=
\nabla\breve{\calL}_e\up{b}(\breve\vbeta\up{b})
=
\frac1{N_b}
\left(
\wt\vH_e\up{b}\breve\vbeta\up{b}
-\wt\vr_e\up{b}
\right).
}
This score includes the historical Taylor transport.
Its expanded representation and the recursive design update
are given in online Appendix~C.3.
To construct the projection direction, define the renewable sample
second-moment matrix
\eqn{
\label{eq:renewable-design-covariance}
\wh\vSigma\up{b}
:=
\frac1{N_b}
\sum_{j=1}^b\sum_{i=1}^{n_j}
\vx_i\up{j}(\vx_i\up{j})\trans.
}
Let $\vSigma:=\mbE(\vx\vx\trans)$ denote the population second-moment
matrix. Under the nonsingularity condition in
Assumption~\ref{ass:design}, define
\eq{
\vu_a^*:=\vSigma^{-1}\va.
}
The leading population curvature is $\tau^2\vSigma$, so the
corresponding inverse-curvature direction is $\tau^{-2}\vu_a^*$.
Assume that the population direction $\vu_a^*$ satisfies
$\|\vu_a^*\|_1\le C_a$, where $C_a>0$ is independent of the
dimension and sample sizes.
Following the constrained $\ell_1$ formulations of
\cite{candes2007dantzig} and \cite{cai2011constrained},
we estimate $\vu_a^*$ at batch $b$ by
\eqn{
\label{eq:online-direction}
\breve\vu_a\up{b}
\in\argmin_{\vu\in\mbR^p}\|\vu\|_1
}
subject to
\eqn{
\label{eq:direction-constraint-1}
\|\va-\wh\vSigma\up{b}\vu\|_\infty
\le\rho\up{b},
}
where $\rho\up{b}>0$ is deterministic.
This linear program uses only the renewable design matrix
$\wh\vSigma\up{b}$.
If the minimizer is not unique, we use a measurable selection based
only on the covariates. If the constraint set is empty, set
$\breve\vu_a\up{b}=\vzero$.
Remark~\ref{rmk:projection} gives conditions ensuring feasibility of
$\vu_a^*$ with probability tending to one in the inference regime.

Combining the renewable score and the estimated projection direction,
we define the online one-step estimator of $\vartheta_a^*$ by
\eqn{
\label{eq:debiased-estimator}
\wt\vartheta_a\up{b}
:=
\va\trans\breve\vbeta\up{b}
-\frac1{\tau^2}
(\breve\vu_a\up{b})\trans\breve\vg_e\up{b}.
}

\subsection{Renewable robust variance estimation}
\label{subsec-online-variance}

For theoretical analysis, define the oracle expected shortfall residual
$r_{e,i}^{*,(j)}
:=Z_i\up{j}(\valpha^*)-\tau(\vx_i\up{j})\trans\vbeta^*$,
and the corresponding oracle score
$\vs_{e,i}^{*,(j)}
:=-\tau\vx_i\up{j}\psi_{\kappa_j}(r_{e,i}^{*,(j)})$.
Define the cumulative oracle score covariance by
\eqn{
\label{eq:oracle-score-covariance}
\vV_{e,N_b}^*
:=
\frac1{N_b}
\sum_{j=1}^b\sum_{i=1}^{n_j}
\operatorname{Var}(\vs_{e,i}^{*,(j)}).
}
The corresponding asymptotic variance of the projected estimator is
\eqn{
\label{eq:oracle-projected-variance}
(\sigma_{a,N_b}^*)^2
:=
\frac1{\tau^4}
(\vu_a^*)\trans\vV_{e,N_b}^*\vu_a^*.
}

For robust variance estimation, let $\gamma_j>0$ be a deterministic
truncation level, which may differ from the estimation robustification
parameter $\kappa_j$.
After obtaining $\breve\valpha\up{j}$ and $\breve\vbeta\up{j}$,
define
\eqn{
\label{eq:variance-score}
\breve\vs_{\gamma,i}\up{j}
:=
-\tau\vx_i\up{j}
\psi_{\gamma_j}
\left(r_{e,i}\up{j}(\breve\vbeta\up{j})\right),
\qquad i=1,\ldots,n_j.
}
To avoid storing historical individual-level scores, recursively maintain
\eq{
\wt{\mathbf m}_e\up{b}
=
\wt{\mathbf m}_e\up{b-1}
+\sum_{i=1}^{n_b}\breve\vs_{\gamma,i}\up{b}
\quad\text{and}\quad
\wt{\vV}_e\up{b}
=
\wt{\vV}_e\up{b-1}
+\sum_{i=1}^{n_b}
\breve\vs_{\gamma,i}\up{b}
(\breve\vs_{\gamma,i}\up{b})\trans,
}
with $\wt{\mathbf m}_e\up{0}=\mathbf0$ and
$\wt{\vV}_e\up{0}=\mathbf0$.
The globally centred renewable covariance estimator is
\eqn{
\label{eq:renewable-covariance}
\wh\vV_e\up{b}
:=
\frac1{N_b}\wt{\vV}_e\up{b}
-
\left(\frac1{N_b}\wt{\mathbf m}_e\up{b}\right)
\left(\frac1{N_b}\wt{\mathbf m}_e\up{b}\right)\trans.
}
The estimated asymptotic variance of $\wt\vartheta_a\up{b}$ is then
\eqn{
\label{eq:projected-variance}
(\wh\sigma_a\up{b})^2
:=
\frac1{\tau^4}
(\breve\vu_a\up{b})\trans
\wh\vV_e\up{b}\breve\vu_a\up{b}.
}
Under the conditions given in Section~\ref{sec:theory},
the studentized estimator satisfies
\eqn{
\label{eq:online-asymptotic-normality}
\frac{
\sqrt{N_b}(\wt\vartheta_a\up{b}-\vartheta_a^*)
}{
\wh\sigma_a\up{b}
}
\overset{d}{\to}N(0,1).
}
Let $z_{1-\delta/2}$ denote the $(1-\delta/2)$-quantile of the
standard normal distribution.
A pointwise asymptotic $100(1-\delta)\%$ confidence interval for
$\vartheta_a^*$ is
\eqn{
\label{eq:online-ci}
\calI_a\up{b}(1-\delta)
=
\left[
\wt\vartheta_a\up{b}
-z_{1-\delta/2}\frac{\wh\sigma_a\up{b}}{\sqrt{N_b}},
\quad
\wt\vartheta_a\up{b}
+z_{1-\delta/2}\frac{\wh\sigma_a\up{b}}{\sqrt{N_b}}
\right].
}

For testing $H_0:\vartheta_a^*=c_0$ versus
$H_1:\vartheta_a^*\neq c_0$, define
\eqn{
\label{eq:studentized-statistic}
T_a\up{b}
:=
\frac{
\sqrt{N_b}(\wt\vartheta_a\up{b}-c_0)
}{
\wh\sigma_a\up{b}
}.
}
Under $H_0$, $T_a\up{b}\overset{d}{\to}N(0,1)$, and hence
$H_0$ is rejected at the significance level $\delta$ whenever
$|T_a\up{b}|>z_{1-\delta/2}$.
The above inference is pointwise for a prespecified batch $b$.
Sequentially valid inference under data-dependent stopping is
beyond the scope of this paper.

\section{Theoretical properties}
\label{sec:theory}

We establish simultaneous estimation bounds for the two-step
renewable procedure, followed by a Bahadur representation and
pointwise asymptotic inference.
Technical error bounds and auxiliary lemmas are given in online
Appendix~A; all main theorem proofs are in online Appendix~B.
Throughout, $B$ is a deterministic terminal batch and
$N_b=\sum_{j=1}^b n_j$.
Within each row of the triangular array, the observations have a
common dimension $p=p_B$, which may increase as $N_B\to\infty$.
For $t\ge1$, let $L_B(t):=t+\log(2pB)$.
Constants $C,c>0$ may vary from line to line.
Constants in the deterministic error bounds are chosen to be
sufficiently large.
Denote $\vSigma:=\mbE(\vx\vx\trans)$,
$\|\vv\|_{\vSigma}:=(\vv\trans\vSigma\vv)^{1/2}$,
and let $S_q=\supp(\valpha^*)$ and $S_e=\supp(\vbeta^*)$
with $s_q=|S_q|$, $s_e=|S_e|$.

For each coefficient update, use a measurable minimizer whenever one
exists. On a sample path where an update has no minimizer, set that update
to zero and continue the recursion.
The existence results below show that this convention is used only
on events of vanishing probability in the stated asymptotic regimes.

\subsection{Regularity conditions}

\begin{assumption}
\label{ass:design}
The joint conditional quantile and expected shortfall model in
\eqref{eq:model} holds.
The observations are independent and identically distributed,
and the batch partition is deterministic.
The quantile level satisfies $\tau\in[\ul\tau,1-\ul\tau]$
for a fixed $\ul\tau\in(0,1/2)$.
There exist constants $B_x,c_\Sigma,C_\Sigma>0$ such that
$\|\vx\|_\infty\le B_x$ a.s., and
$c_\Sigma\le\lambda_{\min}(\vSigma)
\le\lambda_{\max}(\vSigma)\le C_\Sigma$.
Moreover, for some fixed $\mu_4<\infty$,
\eq{
\sup_{\vv\ne\mathbf0}
\frac{\mbE|\vx\trans\vv|^4}
{(\vv\trans\vSigma\vv)^2}
\le\mu_4.
}
\end{assumption}

\begin{assumption}
\label{ass:quantile}
Let $\varepsilon_q=y-\vx\trans\valpha^*$.
For some fixed $\delta_q>0$ and almost every $\vx$, the
conditional density satisfies
$0<\ul f\le f_{\varepsilon_q\mid\vx}(u\mid\vx)
\le\ol f<\infty$, $|u|\le\delta_q$, and
\eq{
|f_{\varepsilon_q\mid\vx}(u\mid\vx)
-f_{\varepsilon_q\mid\vx}(v\mid\vx)|
\le L_f|u-v|,
\qquad |u|,|v|\le\delta_q.
}
In particular, $F_{\varepsilon_q\mid\vx}(0\mid\vx)=\tau$.
The kernel $K$ is a symmetric, bounded probability density
supported on $[-A_K,A_K]$, with a bounded derivative on $\mbR$.
The bandwidths $h_j>0$ are deterministic and satisfy
$\max_{1\le j\le B}h_j\to0$.
\end{assumption}

\begin{assumption}
\label{ass:es}
Let $r_e^*=Z(\valpha^*)-\tau\vx\trans\vbeta^*$.
The model implies $\mbE(r_e^*\mid\vx)=0$.
For some fixed $q>2$ and $M_q<\infty$,
$\mbE(|r_e^*|^q\mid\vx)\le M_q$ a.s.
For constants $t_0,C_0>0$, uniformly over $1\le j\le B$,
\eq{
\mbP\left(
\big||r_e^*|-\kappa_j\big|\le u\mid\vx
\right)
\le C_0u,
\qquad 0<u\le t_0.
}
The robustification levels are deterministic and satisfy
$\min_{1\le j\le B}\kappa_j\to\infty$.
\end{assumption}

Assumptions~\ref{ass:design}--\ref{ass:es} control the design,
local quantile curvature, and Huberization errors.
The bandwidth and robustification conditions apply to every batch,
including the first, so $h_1\to0$ and $\kappa_1\to\infty$ are required.

\subsection{Online estimation errors}

Recall that $N_b=\sum_{j=1}^b n_j$,
$L_B(t)=t+\log(2pB)$, and $s_q=|\supp(\valpha^*)|$.
Fix $t\ge1$ and deterministic tuning parameters
$\lambda_q\up{j}>0$.
For a sufficiently large fixed constant $C_q$, define
$r_{q0,j}:=C_q\sqrt{s_q}\lambda_q\up{j}$,
$r_{q1,j}:=C_qs_q\lambda_q\up{j}$, and
$\calN_{q,j}:=
\{\valpha\in\mbR^p:
\|\valpha-\valpha^*\|_{\vSigma}\le r_{q0,j},
\|\valpha-\valpha^*\|_1\le r_{q1,j}\}$.
The local Hessian fluctuation and gradient Taylor remainder
are bounded using
\al{
\zeta_{K,j}(t)
&:=
\sqrt{\frac{L_B(t)}{n_jh_j}}
+\frac{L_B(t)}{n_jh_j}
+\frac{r_{q1,j}}{h_j^2}
\sqrt{\frac{L_B(t)}{n_j}},\\
\eta_{q,j}(t)
&:=
r_{q0,j}^2+r_{q1,j}\zeta_{K,j}(t).
}
Define their cumulative contributions by
$\bar h_b^2:=N_b^{-1}\sum_{j=1}^b n_jh_j^2$,
$\bar\eta_{q,b}(t):=
N_b^{-1}\sum_{j=1}^{b-1}n_j\eta_{q,j}(t)$.
The historical sum is zero when $b=1$.
For curvature control, let
\eq{
\chi_{q,j}(t):=h_j+r_{q0,j}+s_q\zeta_{K,j}(t),
\qquad
\bar\chi_{q,b}(t)
:=
\frac1{N_b}\sum_{j=1}^b n_j\chi_{q,j}(t).
}

The renewable quantile score at $\valpha^*$ is controlled by
\eqn{
\label{eq:Lambda-q}
\Lambda_{q,b}(t)
:=
C\left(
\sqrt{\frac{L_B(t)}{N_b}}
+\frac{L_B(t)}{N_b}
+\bar h_b^2+\bar\eta_{q,b}(t)
\right),
}
where $C$ is sufficiently large.
The first two terms bound the stochastic fluctuation,
$\bar h_b^2$ bounds the smoothing bias, and
$\bar\eta_{q,b}(t)$ bounds the accumulated Taylor error.
Lemma~A.3 gives
$\|\nabla\breve{\calL}_q\up{b}(\valpha^*)\|_\infty
\le\Lambda_{q,b}(t)$ on its concentration event, provided that
$\breve\valpha\up{j}\in\calN_{q,j}$ for all $j<b$.
The following theorem establishes this localization successively
over batches by combining the score bound with local curvature.

\begin{thm}
\label{thm:quantile-rate}
Suppose Assumptions~\ref{ass:design} and
\ref{ass:quantile} hold, and
$A_Kh_j+B_xr_{q1,j}\le\delta_q/2$, $1\le j\le B$.
Assume further that
$\sup_{1\le b\le B}\bar\chi_{q,b}(t)=o(1)$, and
$\lambda_q\up{b}\ge2\Lambda_{q,b}(t)$, $1\le b\le B$.
For all sufficiently large $N_B$, with probability at least
$1-Ce^{-t}$, every renewable quantile update has a minimizer,
and every minimizer satisfies
\eq{
\|\breve\valpha\up{b}-\valpha^*\|_{\vSigma}
\le C_q\sqrt{s_q}\lambda_q\up{b},
\qquad\qquad
\|\breve\valpha\up{b}-\valpha^*\|_1
\le C_qs_q\lambda_q\up{b},
}
simultaneously over $1\le b\le B$.
Hence $\breve\valpha\up{b}\in\calN_{q,b}$ for every batch
on the same event.
\end{thm}

The prediction and $\ell_1$ bounds are both used in the
expected shortfall stage. When
$\lambda_q\up{b}\asymp\sqrt{L_B(t)/N_b}$
satisfies the conditions of Theorem~\ref{thm:quantile-rate},
the corresponding error bounds have orders
$\sqrt{s_qL_B(t)/N_b}$ and $s_q\sqrt{L_B(t)/N_b}$.
The explicit tuning requirements and comparison with
offline quantile regression are given in online Appendix~C.4.

We next consider the renewable expected shortfall estimator.
Recall that $s_e=|\supp(\vbeta^*)|$.
For deterministic tuning parameters $\lambda_e\up{j}>0$, define
\eq{
r_{e0,j}:=C_e\frac{\sqrt{s_e}\lambda_e\up{j}}{\tau},
\qquad
r_{e1,j}:=C_e\frac{s_e\lambda_e\up{j}}{\tau},
\qquad
\bar r_{1,j}:=r_{q1,j}+\tau r_{e1,j},
}
where $C_e$ is a sufficiently large fixed constant.
For $\valpha\in\calN_{q,j}$ and
$\|\vbeta-\vbeta^*\|_1\le r_{e1,j}$, the fitted and oracle
residuals satisfy
$|Z_i\up{j}(\valpha)
-\tau(\vx_i\up{j})\trans\vbeta-r_{e,i}^{*,(j)}|
\le B_x\bar r_{1,j}$.

Define
\eq{
\eta_{\alpha,j}(t)
:=
r_{q0,j}^2+\kappa_j^{-q}r_{q1,j}
+r_{q1,j}\left(
\sqrt{\frac{L_B(t)}{n_j}}
+\frac{L_B(t)}{n_j}
\right),
}
and
\eq{
\eta_{eT,j}(t)
:=
r_{e1,j}\left(
\bar r_{1,j}
+\sqrt{\frac{\bar r_{1,j}L_B(t)}{n_j}}
+\frac{L_B(t)}{n_j}
\right).
}
Their cumulative terms are
$\bar\eta_{\alpha,b}(t)
:=N_b^{-1}\sum_{j=1}^b n_j\eta_{\alpha,j}(t)$,
$\bar\eta_{eT,b}^{\rm hist}(t)
:=N_b^{-1}\sum_{j=1}^{b-1}n_j\eta_{eT,j}(t)$.
The generated-response term includes the current batch.
The Taylor term includes only historical batches and is zero
when $b=1$.

For $a>0$, write
$\bar\kappa_{a,b}:=
N_b^{-1}\sum_{j=1}^b n_j\kappa_j^{-a}$,
$\kappa_{\max,b}:=\max_{1\le j\le b}\kappa_j$.
Define
\eqn{
\label{eq:Lambda-e}
\Lambda_{e,b}(t)
:=
C\left(
\sqrt{\frac{L_B(t)}{N_b}}
+\frac{\kappa_{\max,b}L_B(t)}{N_b}
+\bar\kappa_{q-1,b}
+\bar\eta_{\alpha,b}(t)
+\tau\bar\eta_{eT,b}^{\rm hist}(t)
\right).
}
The first two terms bound the oracle score fluctuation,
and $\bar\kappa_{q-1,b}$ bounds the Huberization bias.
The remaining terms account for the fitted pseudo-responses
and historical Taylor approximations.

For the curvature comparison in the proofs, write
$\breve\vJ_e\up{b}=N_b^{-1}\wt\vH_e\up{b}$ and define
\eqn{
\label{eq:huber-curvature-mismatch}
\vD_{e,b}
:=
\tau^{-2}\breve\vJ_e\up{b}-\wh\vSigma\up{b}.
}
For the inference expansion, the all-batch Taylor bound is
\eq{
\bar\eta_{eT,b}^{\rm all}(t)
:=
\frac1{N_b}\sum_{j=1}^b n_j\eta_{eT,j}(t).
}

For design concentration and Huber curvature, define
\eq{
\delta_{\Sigma,b}(t)
:=
CB_x^2\left(
\sqrt{\frac{L_B(t)}{N_b}}
+\frac{L_B(t)}{N_b}
\right),
}
and
\eq{
\delta_{H,b}(t)
:=
\frac{CB_x^2}{N_b}
\sum_{j=1}^b n_j
\left(
M_q\kappa_j^{-q}
+\sqrt{\frac{M_q\kappa_j^{-q}L_B(t)}{n_j}}
+\frac{L_B(t)}{n_j}
\right).
}
The constants in these bounds and in
\eqref{eq:Lambda-e} are fixed sufficiently large.

\begin{thm}
\label{thm:es-rate}
Suppose Assumptions~\ref{ass:design}--\ref{ass:es}
and the conditions of Theorem~\ref{thm:quantile-rate} hold.
Assume $B_x\bar r_{1,j}\le\min\{t_0,\kappa_j/2\}$,
$1\le j\le B$, and
$\sup_{1\le b\le B}
s_e\{\delta_{\Sigma,b}(t)+\delta_{H,b}(t)\}=o(1)$.
If $\lambda_e\up{b}\ge2\Lambda_{e,b}(t)$,
$1\le b\le B$, then, for all sufficiently large $N_B$,
with probability at least $1-Ce^{-t}$, every renewable
expected shortfall update has a minimizer, and every
minimizer satisfies
\eq{
\|\breve\vbeta\up{b}-\vbeta^*\|_{\vSigma}
\le C_e\frac{\sqrt{s_e}\lambda_e\up{b}}{\tau},
\qquad\qquad
\|\breve\vbeta\up{b}-\vbeta^*\|_1
\le C_e\frac{s_e\lambda_e\up{b}}{\tau},
}
simultaneously over $1\le b\le B$.
\end{thm}

\begin{rmk}
\label{rmk:tuning-localization}
The tuning parameters and radii are deterministic.
The score bounds use only estimates available at the relevant update,
so localization is established recursively in the order of the two stages.
\end{rmk}

The estimation bounds above control the coefficient errors.
Inference on $\va\trans\vbeta^*$ additionally requires a
stable estimate of $\vu_a^*=\vSigma^{-1}\va$.
We use the design-based Dantzig program in
\eqref{eq:online-direction}--\eqref{eq:direction-constraint-1},
whose feasibility and stability are established in Lemma~A.11.

\begin{rmk}
\label{rmk:projection}
Under Assumption~\ref{ass:design}, let $\va$ be deterministic
within each row, with $\|\va\|_2=1$.
Suppose $\vu_a^*=\vSigma^{-1}\va$ and
$\|\vu_a^*\|_1\le C_a$, where $C_a>0$ is independent of the
dimension and sample sizes.
Assume the tuning parameters are deterministic and satisfy
$\rho\up{b}>0$ and
$\rho\up{b}\ge C_a\delta_{\Sigma,b}(t)$.
When the minimizer is not unique, use a measurable selection
depending only on the observed covariates.

By Lemma~A.11, with probability at least $1-Ce^{-t}$,
simultaneously over batches satisfying these conditions,
the Dantzig program has a minimizer and every minimizer satisfies
$\|\breve\vu_a\up{b}\|_1\le\|\vu_a^*\|_1\le C_a$ and
\eqn{
\label{eq:direction-stability}
\|\breve\vu_a\up{b}-\vu_a^*\|_{\vSigma}^2
\le
2C_a\left(\rho\up{b}+C_a\delta_{\Sigma,b}(t)\right).
}
The sample $\ell_1$ bound follows from Dantzig optimality
and feasibility of $\vu_a^*$.
At a prespecified deterministic batch sequence with
$N_b\to\infty$, if the conditions hold with
$t=t_{N_b}\to\infty$ and $\rho\up{b}\to0$, then
$\|\breve\vu_a\up{b}-\vu_a^*\|_{\vSigma}=o_p(1)$.
\end{rmk}

\begin{rmk}
\label{rmk:direction-sparsity}
The fixed $\ell_1$ bound does not impose support sparsity on $\vu_a^*$.
The covariate-only direction permits the conditional variance argument
in Lemma~A.11; neither $\ell_1$ consistency nor support recovery is required.
\end{rmk}

These direction bounds, together with the coefficient estimation bounds,
yield the linear representation established next.

\subsection{Bahadur representation and asymptotic normality}

Recall the oracle residual and score
$r_{e,i}^{*,(j)}
=Z_i\up{j}(\valpha^*)-\tau(\vx_i\up{j})\trans\vbeta^*$
and
$\vs_{e,i}^{*,(j)}
=-\tau\vx_i\up{j}\psi_{\kappa_j}(r_{e,i}^{*,(j)})$.
Define the conditionally centred score average by
\eq{
\bar\vs_e\up{b}
:=
\frac1{N_b}\sum_{j=1}^b\sum_{i=1}^{n_j}
\left\{
\vs_{e,i}^{*,(j)}
-\mbE[\vs_{e,i}^{*,(j)}\mid\vx_i\up{j}]
\right\}.
}
Define
\eqn{
\label{eq:bahadur-error-bound}
\mathfrak B_b(t)
:=
\rho\up{b}r_{e1,b}
+C_a\delta_{H,b}(t)r_{e1,b}
+\frac{C_a}{\tau^2}
\left(
\bar\kappa_{q-1,b}
+\bar\eta_{\alpha,b}(t)
+\tau\bar\eta_{eT,b}^{\rm all}(t)
\right).
}
Its five terms control the Dantzig approximation, curvature mismatch,
Huberization bias, generated-response error, and Taylor transport.
The bound $\bar\eta_{eT,b}^{\rm all}(t)$ includes the current batch:
inference expands every stored score about $\vbeta^*$, whereas
estimation approximates only historical losses.
The exact decompositions are derived in online Appendix~B.3.

\begin{thm}
\label{thm:bahadur}
Suppose the conditions of Theorems~\ref{thm:quantile-rate}
and \ref{thm:es-rate} hold, together with the Dantzig
conditions in Remark~\ref{rmk:projection}.
Then, for all sufficiently large $N_B$, with probability
at least $1-Ce^{-t}$, simultaneously over batches satisfying
the Dantzig tuning conditions,
\eq{
\left|
\wt\vartheta_a\up{b}-\vartheta_a^*
+\tau^{-2}(\breve\vu_a\up{b})\trans\bar\vs_e\up{b}
\right|
\le C\mathfrak B_b(t).
}
At a prespecified deterministic batch sequence $b=b_{N_B}$
with $N_b\to\infty$, suppose all preceding conditions hold
with $t=t_{N_b}\to\infty$ and
$\sqrt{N_b}\mathfrak B_b(t_{N_b})=o(1)$.
Then
\eq{
\sqrt{N_b}(\wt\vartheta_a\up{b}-\vartheta_a^*)
=
-\frac{\sqrt{N_b}}{\tau^2}
(\breve\vu_a\up{b})\trans\bar\vs_e\up{b}
+o_p(1).
}
\end{thm}

To obtain a normal approximation, the estimated direction
and conditional centring must be replaced by their oracle counterparts.
Recall the oracle variance $(\sigma_{a,N_b}^*)^2$ in
\eqref{eq:oracle-projected-variance}.

\begin{thm}
\label{thm:asymptotic-normality}
Suppose the conditions of Theorem~\ref{thm:bahadur} hold
at a prespecified deterministic batch sequence $b=b_{N_B}$,
with $N_b\to\infty$ and $t=t_{N_b}\to\infty$.
All inherited conditions are evaluated at this same sequence
$t=t_{N_b}$.
The loading is deterministic within each row, and the Dantzig
direction follows the covariate-only selection and infeasibility
convention in Section~\ref{sec-online-inference}.
Assume $\sqrt{N_b}\mathfrak B_b(t_{N_b})=o(1)$,
$\rho\up{b}=o(1)$, and
$0<c_\sigma\le(\sigma_{a,N_b}^*)^2\le C_\sigma<\infty$.
Then
\al{
\sqrt{N_b}(\wt\vartheta_a\up{b}-\vartheta_a^*)
={}&
-\frac1{\tau^2\sqrt{N_b}}
\sum_{j=1}^b\sum_{i=1}^{n_j}
(\vu_a^*)\trans
\left(
\vs_{e,i}^{*,(j)}-\mbE\vs_{e,i}^{*,(j)}
\right)
+o_p(1),
}
and
\eq{
\frac{
\sqrt{N_b}(\wt\vartheta_a\up{b}-\vartheta_a^*)
}{
\sigma_{a,N_b}^*
}
\overset{d}{\to}N(0,1).
}
\end{thm}

The variance may vary along the array; it need not converge to a fixed
constant. The root-$N_b$ remainder condition controls clipping bias
and both generated-response and transport errors, in addition to the
projection error. The moment condition $q>2$ alone does not ensure
that these errors are negligible. Their cumulative bounds must also
vanish at the required scale.

\begin{rmk}
\label{rmk:design-only-inference}
Direction replacement conditions on the covariates.
Response-dependent directions or tuning require a separate argument.
The batch logarithm in $L_B(t)$ is retained to localize historical
estimates, even for inference at a single batch.
\end{rmk}

\subsection{Variance consistency and inference}

The normal approximation in
Theorem~\ref{thm:asymptotic-normality} involves the unknown
oracle variance $(\sigma_{a,N_b}^*)^2$.
We use the projected variance estimator in
\eqref{eq:projected-variance}, based on the globally centred
covariance estimator in \eqref{eq:renewable-covariance}.
Let $\wh\sigma_a\up{b}$ be the nonnegative square root.
When $\wh\sigma_a\up{b}=0$, set the studentized statistic to zero.
For deterministic variance truncation levels $\gamma_j\ge1$, define
\al{
\delta_{V,b}(t)
:=C\Bigg[&
\left(\max_{1\le j\le b}\gamma_j\right)^2
\left(
\sqrt{\frac{L_B(t)}{N_b}}
+\frac{L_B(t)}{N_b}
\right)
+\frac1{N_b}\sum_{j=1}^b n_j\gamma_j\bar r_{1,j}
\\
&+\frac1{N_b}\sum_{j=1}^b n_j\gamma_j^{-(q-2)}
+\bar\kappa_{q-2,b}
+
\left(
\rho\up{b}+C_a\delta_{\Sigma,b}(t)
\right)^{1/2}
\Bigg],
}
where $C$ is sufficiently large and may depend on $C_a$
and the lower bound on $\tau$.
The first term bounds fluctuations of the truncated oracle
second moments. The next three terms account for fitted residuals
and truncation at $\gamma_j$ and $\kappa_j$.
The last term bounds the error from estimating the projection direction.
Lemma~A.12 bounds the projected variance error by $\delta_{V,b}(t)$
on the common concentration and localization event.
Combined with Theorem~\ref{thm:asymptotic-normality},
this gives the following result.

\begin{thm}
\label{thm:studentized}
Suppose the conditions of
Theorem~\ref{thm:asymptotic-normality} hold at a
prespecified deterministic batch sequence $b=b_{N_B}$,
with $N_b\to\infty$ and $t=t_{N_b}\to\infty$.
If the deterministic variance truncation levels satisfy
$\gamma_j\ge1$ for $1\le j\le b$ and
$\delta_{V,b}(t_{N_b})=o(1)$, then
\eq{
(\wh\sigma_a\up{b})^2-(\sigma_{a,N_b}^*)^2
\overset{p}{\to}0.
}
Moreover,
$\wh\sigma_a\up{b}/\sigma_{a,N_b}^*
\overset{p}{\to}1$,
$\mbP(\wh\sigma_a\up{b}>0)\to1$, and
\eq{
\frac{
\sqrt{N_b}(\wt\vartheta_a\up{b}-\vartheta_a^*)
}{
\wh\sigma_a\up{b}
}
\overset{d}{\to}N(0,1).
}
For every fixed $\delta\in(0,1)$, the confidence interval
in \eqref{eq:online-ci} therefore satisfies
\eq{
\mbP\left\{
\vartheta_a^*\in\calI_a\up{b}(1-\delta)
\right\}
\to1-\delta.
}
\end{thm}

The confidence interval can thus be computed from the renewable
estimates and summaries available at batch $b$.
Its coverage is pointwise at the prespecified batch sequence.
Validity under data-dependent stopping would require a separate argument.

\section{Simulation studies}
\label{sec:simulation}

We compare the proposed renewable procedure with a cumulative offline
benchmark that refits the two models using all observations available
at each batch, and the method of \citet{rao2026renewable}.

\subsection{Simulation setup}

We generate data from
\[
Y_i=\vx_i\trans\vtheta^*+\epsilon_i,
\qquad
\vx_i=(1,\bm w_i\trans)\trans\in\mbR^p.
\]
The errors $\epsilon_i$ are independent of the covariates $\vx_i$.
Let $u_{ik}$ be independent ${\rm Unif}[-\sqrt3,\sqrt3]$ variables
and set
$w_{i1}=u_{i1}$,
$w_{ik}=\rho w_{i,k-1}+\sqrt{1-\rho^2}u_{ik}$
for $2\le k\le p-1$.
Thus, the covariates are bounded and have an AR(1) covariance structure.
The intercept of $\vtheta^*$ is zero, its five nonzero slope
coefficients are $(1,-0.8,0.65,-0.5,0.4)$, and the remaining
coefficients are zero.
We take $\tau=0.1$ and consider four standardized error distributions:
\[
N(0,1),\qquad
\sqrt{1/2}\,t_4,\qquad
\frac{0.9N(0,1)+0.1N(0,5^2)}{\sqrt{3.4}},
\qquad
-\frac{\exp(G)-\exp(1/2)}
{\{(\exp(1)-1)\exp(1)\}^{1/2}},
\]
where $G\sim N(0,1)$.
The third expression denotes a mixture draw before standardization.
For each distribution, its lower $\tau$ quantile $q_\tau^\epsilon$
and lower tail mean
$e_\tau^\epsilon
=\tau^{-1}\mbE\{\epsilon\ind(\epsilon\le q_\tau^\epsilon)\}$
are computed analytically or by one-dimensional root finding.
Hence the population targets are known:
\[
\valpha^*=\vtheta^*+q_\tau^\epsilon\ve_1,
\qquad
\vbeta^*=\vtheta^*+e_\tau^\epsilon\ve_1.
\]

We conduct two experiments under all four error distributions,
with 50 replications for each setting.
In both experiments, the data arrive in $B=10$ batches of equal size,
and we set $\rho=0.5$.
In the first experiment, we set $p=100$ and $n_j=400$,
giving a total sample size of $N_B=4000$, and examine estimation
accuracy and inference after each batch.
In the second experiment, we set $p=500$ and vary the batch size over
$n_j\in\{300,400,500,600\}$, with corresponding total sample sizes
$N_B\in\{3000,4000,5000,6000\}$.
We use the biweight kernel
$K(u)=(15/16)(1-u^2)^2\ind(|u|\le1)$
for the smoothed quantile loss.
The numerical experiments use the
``rolling-original-recalibration'' procedure of \citet{luo2023online}
for tuning.


The theoretical results concern deterministic tuning sequences; they do
not establish validity for arbitrary response-dependent tuning rules.
For inference, we focus on $\beta_2^*=1$.

\subsection{Simulation results}

\begin{figure}[!ht]
\centering
\includegraphics[width=0.95\textwidth]{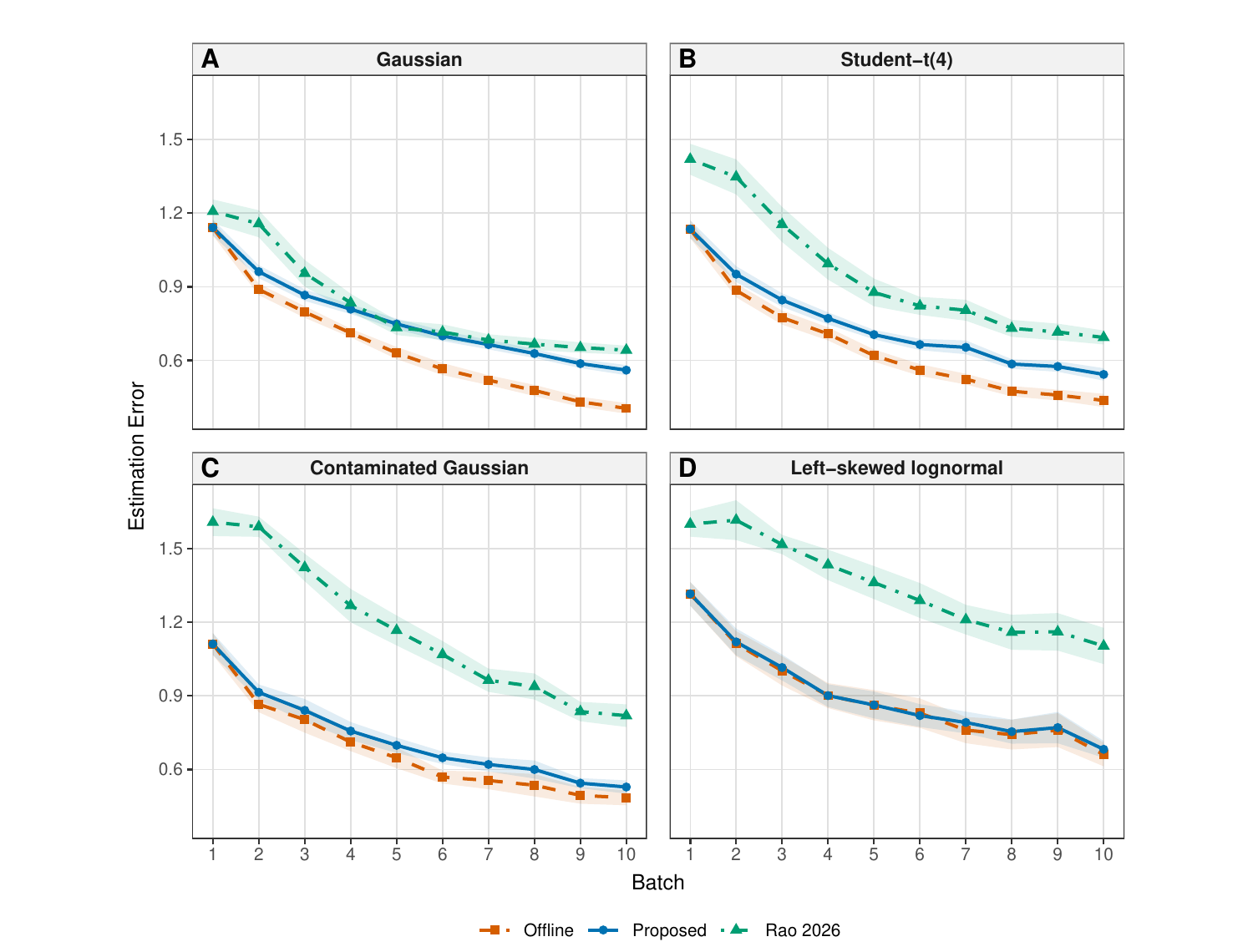}
\caption{
Batchwise $\ell_2$ errors for the proposed renewable estimator, the cumulative offline estimator and the estimator of Rao et al. (2026). Lines are Monte Carlo means and bands are
pointwise 95\% intervals for the means.
}
\label{fig:online-offline}
\end{figure}

\begin{figure}[!ht]
\centering
\includegraphics[width=0.95\textwidth]{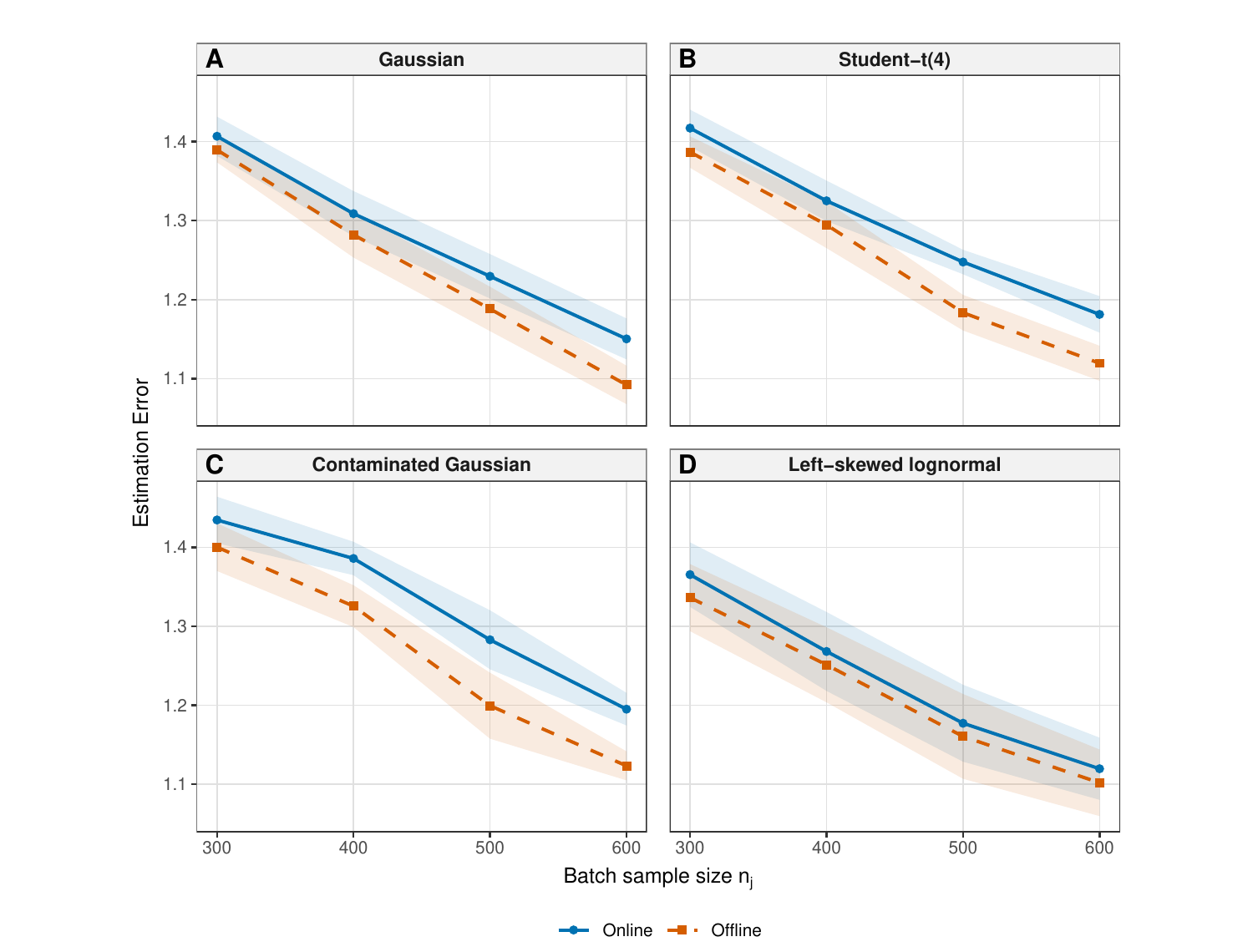}
\caption{
$\ell_2$ errors of the renewable and cumulative offline ES estimators
with different sample sizes. Lines are Monte Carlo means and bands
are pointwise 95\% intervals for the means.
}
\label{fig:vary-n}
\end{figure}

At each batch, we evaluate the ES estimator using the $\ell_2$ error
$\|\widehat\vbeta-\vbeta^*\|_2$.
Figure~\ref{fig:online-offline} reports the estimation errors as
batches accumulate, and Figure~\ref{fig:vary-n} reports the
$\ell_2$ errors for $p=500$ under different batch sizes.
For the proposed renewable estimator and its offline benchmark,
the error decreases with $n_j$, and the renewable estimator remains
close to the offline benchmark.
Since $N_B=10n_j$, this comparison varies both the batch size and
the total sample size.
The proposed method has smaller errors than the method of
\citet{rao2026renewable}, particularly under heavy-tailed errors,
and remains close to the corresponding offline benchmark.

At every batch, we construct 95\% confidence intervals.
The renewable and offline procedures have similar coverage and interval
length throughout the stream.
Heavy-tailed and left-skewed errors are more demanding in the early
batches, but the adaptive Huber and variance truncation steps keep
the renewable procedure close to cumulative offline inference.
With 50 replications, the binomial Monte Carlo standard error
at a coverage probability of 0.95 is approximately 0.031.

\begin{figure}[!ht]
\centering
\includegraphics[width=0.95\linewidth,height=0.82\textheight,keepaspectratio]{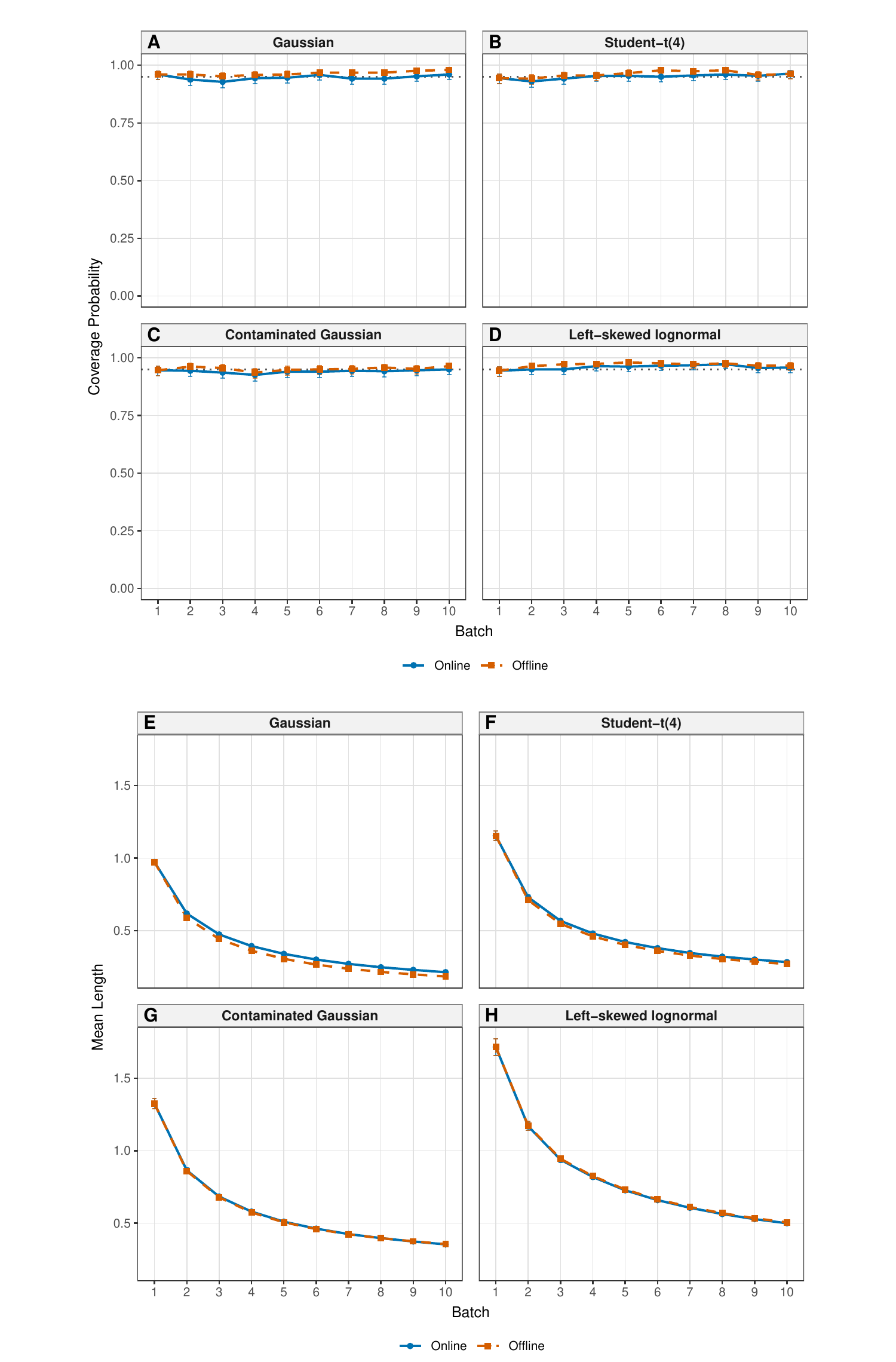}
\caption{
Coverage probabilities (A--D) and average lengths (E--H) of 95\% confidence intervals for $\beta_2^*$.
}
\label{fig:coverage-length}
\end{figure}

\section{An application to flood-insurance claim severity}
\label{sec:real}

We apply the proposed method to the OpenFEMA National Flood Insurance
Program (NFIP) Redacted Claims data, which is available at
\url{https://www.fema.gov/openfema-data-page/nfip-redacted-claims-v3}.
The snapshot used in the analysis was effective on September 8, 2026
and contains 2,725,989 records.
We use the 2009 claims as the initialization batch and process
January 2010 through December 2023 in 168 subsequent monthly batches.
The analysis is a chronological replay of the stated data snapshot.

We retain occupancy codes $1$--$3$ and $11$--$16$, which correspond
to residential structures under the legacy NFIP classification and
the Risk Rating 2.0 classification, respectively.
Including both sets of codes maintains a consistent residential sample
across the change in NFIP coding systems, while excluding non-residential
properties that are subject to different risk characteristics and
insurance provisions.

The final sample contains 672,808 paid building claims.
Let $P_i$ and $C_i$ denote the net building payment and building
coverage, respectively, and define
\[
L_i=100P_i/C_i,\qquad Y_i=-L_i.
\]
Thus, $L_i$ is the percentage of insured building coverage paid on
claim $i$, whereas $Y_i$ is its sign-reversed version and serves as
the response variable in the analysis.
The median payment rate is 15.3\%, and its 90th and 95th percentiles
are 69.4\% and 94.3\%.
With $\tau=0.1$, $-Q_\tau(Y_i\mid\vx_i)$ is the conditional 90th
percentile of the payment rate and $-S_\tau(Y_i\mid\vx_i)$ is its
conditional upper-tail mean.

The regressors include coverage, building and policy age, elevation and
floor variables, seasonal and time terms, property and policy indicators,
and categorical controls for occupancy, location, basement, deductible,
foundation, flood zone, and rating method.
The design includes prespecified squared terms and interactions,
including elevation difference by elevated-building status.
All preprocessing is learned from the 2009 initialization sample
and held fixed throughout the stream. Additional variable-construction
and preprocessing details are given in online Appendix~C.5.

Each month is evaluated using the fit available before that month
and is then used for updating.
We evaluate the predictive performance using four criteria.
The quantile loss measures the accuracy of the conditional quantile
prediction, with smaller values indicating better performance
\citep{koenkerbassett1978regression}.
The exceedance rate is the proportion of observations below the fitted
quantile and should be close to the nominal level $\tau$ under correct
quantile calibration \citep{christoffersen1998evaluating}.


The ES calibration moment is based on the joint identification function
for the conditional quantile and ES; values near zero indicate joint
calibration \citep{fissler2016higher}.
Finally, the FZ0 score jointly evaluates the quantile and ES predictions,
with smaller values indicating better predictive performance
\citep{pattonziegelchen2019dynamic}.
At annual checkpoints, the cumulative offline benchmark refits both
stages from all observations processed up to that date for comparison
with the cumulative renewable fit.
The constructed design has dimension $p=144$.
Counting the initialization batch, there are 169 batches.


\begin{figure}[!ht]
\centering
\includegraphics[width=0.95\textwidth]{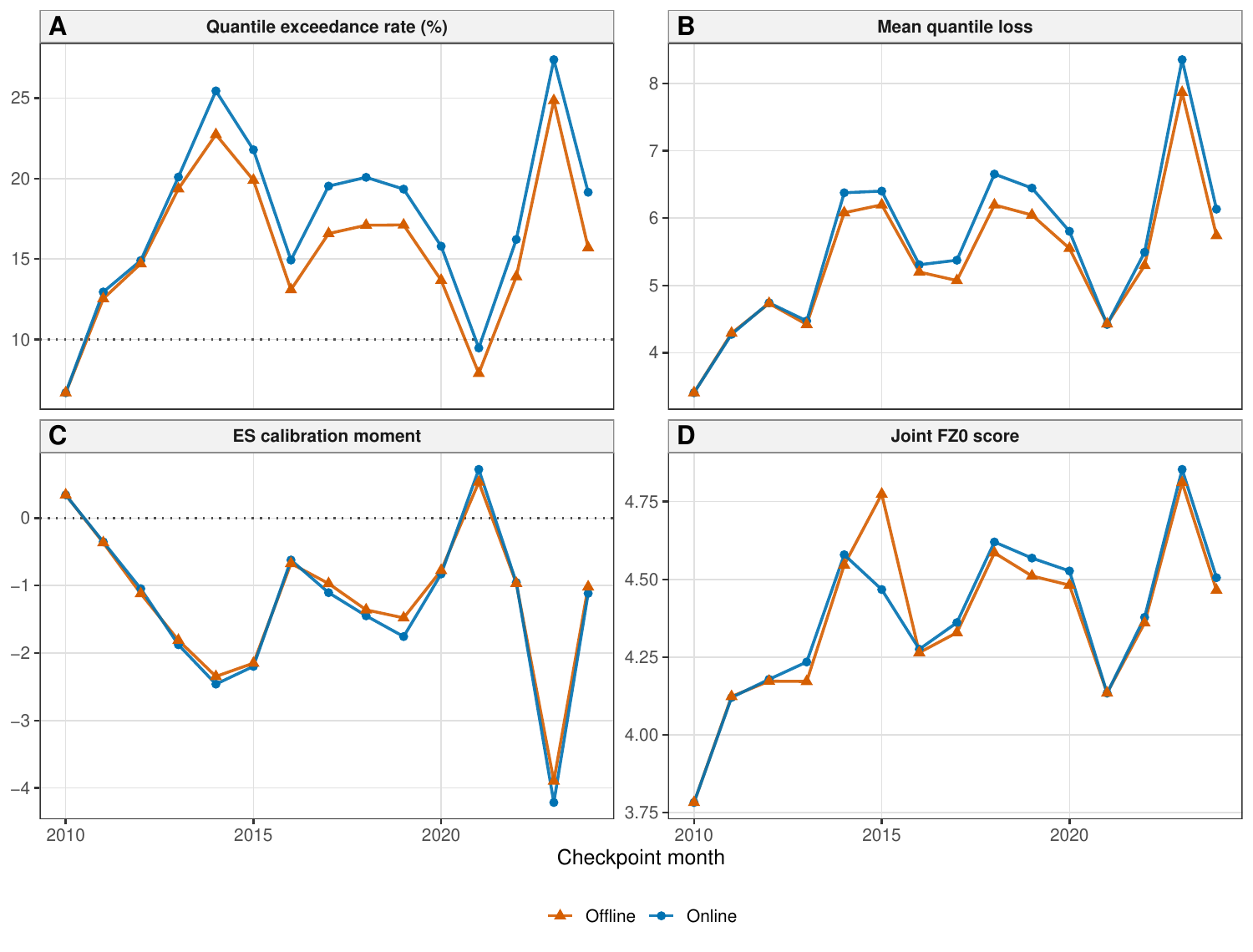}
\caption{
One-step-ahead validation of the renewable quantile--ES model
and annual comparison with cumulative offline refitting.
Quantile and ES predictions are expressed as percentages of
building coverage.
}
\label{fig:real_estimate}
\end{figure}

Figure~\ref{fig:real_estimate} shows that the renewable and offline fits
produce similar quantile and ES predictions at the annual checkpoints.
Their differences are small compared with the pronounced month-to-month
variation in claim severity, while the renewable state has fixed dimension
and does not grow with the number of claims.
The one-step-ahead exceedance rate is often above the nominal 10\% level,
particularly in high-loss months, and the ES calibration moment departs
from zero. These diagnostics indicate imperfect joint calibration.
The close agreement between the renewable and offline fits suggests
that the renewable approximation is not the sole explanation.
Temporal variation, event clustering, and the fixed linear specification
are possible contributing factors.

We consider four prespecified ES coefficients: elevated-building status, post-FIRM construction, floodproofing, and primary-residence status.
At each annual checkpoint, the reported effect is the sign-reversed one-step estimate on the original percentage-point scale.
For binary regressors without interactions, a positive value indicates a higher conditional upper-tail payment rate, holding the remaining covariates fixed.
The elevated-building coefficient is a main-effect term: the contrast for a change in building status also involves the elevation interaction and depends on elevation.
The intervals use the working-independence variance formula; the iid theory does not account for event-level dependence or temporal coefficient changes.

\begin{figure}[!ht]
\centering
\includegraphics[width=0.95\textwidth]{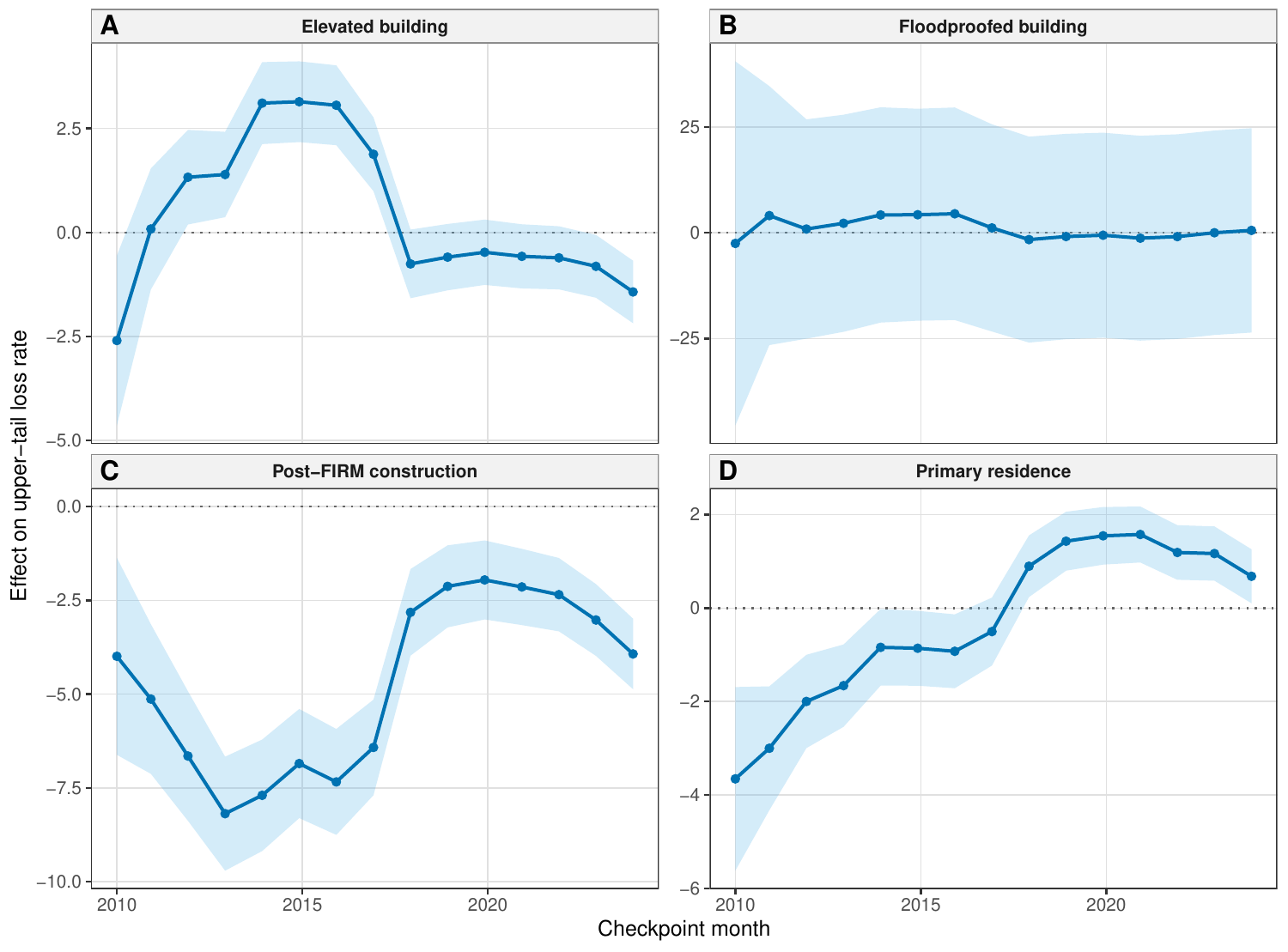}
\caption{
Renewable one-step estimates and pointwise 95\% confidence
intervals for four prespecified associations with upper-tail NFIP
building-payment severity.
}
\label{fig:real_ci}
\end{figure}

Figure~\ref{fig:real_ci} suggests that the conditional associations are not uniformly stable as new claims enter the cumulative sample.
The elevated-building main-effect coefficient changes sign. Because the
model includes an elevation interaction, this coefficient is not a common
contrast across all elevation levels.
The floodproofing coefficient is imprecisely estimated and provides no clear evidence of a systematic association. Post-FIRM construction exhibits the most stable pattern, with a persistently lower upper-tail payment rate, although the association
weakens in later years. The primary-residence coefficient is more sensitive to changes in the
composition of claims.

\section{Conclusion}
\label{sec:conclusion}

We proposed a two-step robust framework for high-dimensional expected-shortfall regression with streaming data.
Gradient-preserving local quadratic summaries retain both historical score and curvature information, while adaptive Huber regression protects the generated-response step against heavy tails.
The inference expansion separates regularization effects from projection and curvature errors, Huberization bias, generated-response error,
and Taylor transport remainders.
The one-step correction removes the leading regularization term;
the remaining errors are controlled by the stated tuning and
remainder conditions. A separately truncated and centred variance summary yields renewable
standard errors. The retained state uses $O(p^2)$ storage,
independently of the number of processed observations, in addition
to the memory needed for the current batch.
Extensions to dependent streams require martingale or mixing central
limit theory and online long-run variance estimation, while exact
computation with ultra-large $p$ additionally requires a structured
or sketched curvature theory.

\section{Competing interests}
No competing interest is declared.



\bibliographystyle{abbrvnat}
\bibliography{online}

\end{document}